\documentclass[11pt]{article}

\usepackage[T1]{fontenc}
\usepackage[utf8]{inputenc}
\usepackage{lmodern}
\usepackage[margin=1in]{geometry}
\usepackage{amsmath,amssymb,amsthm,mathtools}
\usepackage{booktabs}
\usepackage{float}
\usepackage{enumitem}
\usepackage[round]{natbib}
\usepackage[colorlinks=true,linkcolor=blue,citecolor=blue,urlcolor=blue]{hyperref}
\hypersetup{
  pdftitle={The Limits of Stability under Group Strategy-Proofness},
  pdfauthor={Keita Kuwahara and Tohya Sugano},
  pdfsubject={Worst-case stability in two-sided matching},
  pdfkeywords={Two-sided matching, stability, blocking pairs, group strategy-proofness}
}
\usepackage{setspace}
\newtheorem{theorem}{Theorem}
\newtheorem{proposition}{Proposition}
\newtheorem{lemma}{Lemma}
\newtheorem{corollary}{Corollary}
\theoremstyle{definition}
\newtheorem{definition}{Definition}

\newcommand{\hf}{\widehat f}
\newcommand{\pref}{\mathord{\succ}}
\newcommand{\cP}{\mathcal{P}}
\newcommand{\cPc}{\mathcal{P}_{+}}
\newcommand{\Dz}{D_0}
\newcommand{\floor}[1]{\left\lfloor #1\right\rfloor}
\newcommand{\ceil}[1]{\left\lceil #1\right\rceil}

\title{The Limits of Stability under Group Strategy-Proofness\thanks{We thank Sho Mikami for helpful comments. All remaining errors are our own. This work was supported by JSPS KAKENHI Grant Numbers JP26KJ0921 and JP26KJ0926, and by JST ERATO Grant Number JPMJER2301, Japan.}}
\author{Keita Kuwahara\thanks{Graduate School of Economics, The University of Tokyo, 7-3-1 Hongo, Bunkyo-ku, Tokyo 113-0033, Japan. \texttt{kuke0303@g.ecc.u-tokyo.ac.jp}.}
\and Tohya Sugano\thanks{Graduate School of Economics, The University of Tokyo, 7-3-1 Hongo, Bunkyo-ku, Tokyo 113-0033, Japan. \texttt{sugano-tohya1011@g.ecc.u-tokyo.ac.jp}.}}
\date{\today}

\begin{document}
\maketitle

\begin{abstract}
\noindent In two-sided one-to-one matching, group strategy-proofness is incompatible with stability in general. How stable can such mechanisms be? We propose \emph{Serial Pair Dictatorship}, which lets successive pairs of workers choose their favorites among the remaining firms. It satisfies strong group strategy-proofness and minimizes the worst-case number of blocking pairs even under the weaker requirement that no coalition can strictly benefit all its members by misreporting. Requiring individual rationality raises the minimum worst-case share of all worker--firm pairs that block from at most half to nearly one as both sides grow.

\end{abstract}

\clearpage
\section{Introduction}

In one-to-one matching between workers and firms, deferred acceptance produces a stable matching \citep{gale1962college} and protects the proposing side against coalitional manipulation \citep[Theorem~17]{dubins1981machiavelli}, but no stable mechanism is strategy-proof for both sides \citep{roth1982economics}. We ask how close to stability a mechanism can come if no coalition, drawn from either side or both, can make all its members strictly better off by misreporting. The answer is: not very close. In large balanced markets, even the best such mechanism leaves roughly half of all worker--firm pairs blocking in the worst case, and nearly all of them once individual rationality is required.

We call this requirement \emph{weak group strategy-proofness}. A blocking pair is a worker and a firm who both prefer each other to their assignments. Each blocking pair is an opportunity to bypass the mechanism: regional clearinghouses for British physicians whose outcomes left such opportunities tended to fail, while those producing stable matchings survived \citep{roth1991natural}. In school choice, the same pairs are instances of justified envy. Their number is thus a natural measure of how far a matching falls short of stability \citep{abraham2006almost,eriksson2008instability}.

We first compare weakly group strategy-proof mechanisms without requiring individual rationality: a mechanism may assign an agent a partner they rank below being unmatched. For each such mechanism, we count these pairs at the preference profile where they are most numerous, then minimize that worst-case count across mechanisms. With $m$ workers and $n\ge m$ firms, the minimum is $\floor{(m-1)^2/2}$, both on the full preference domain and when every agent ranks all partners above being unmatched. Serial Pair Dictatorship attains this minimum by processing successive pairs of workers and letting a firm resolve a conflict when both workers choose it. It also satisfies strong group strategy-proofness: no coalition can make one member strictly better off without making another worse off. Weak group strategy-proofness, unlike the strong version, permits bossy mechanisms, in which an agent can change other agents' assignments without changing their own, but this extra freedom does not lower the minimum.

The lower bound rests on one consequence of weak group strategy-proofness. Fix a group of agents, each with two possible reports and a set of outcomes that is an upper set under both. The mechanism cannot place every member of the group in their set at one combination of these reports and no member at another. Combining this property with signed sums over profiles, we construct a profile at which the selected matching has at least $\floor{(m-1)^2/2}$ blocking pairs. The argument never uses nonbossiness.

With complete acceptance, the same minimum is attainable even if the mechanism is required to be Pareto efficient both for workers and for all agents jointly; Serial Pair Dictatorship achieves both. In balanced markets the same holds for firms, but when firms outnumber workers, requiring efficiency for firms can raise the minimum.

A matching can also fail to be stable because a matched agent prefers being unmatched. Counting such agents along with blocking pairs raises the minimum by at most $m$ relative to counting blocking pairs alone. A variant of Serial Pair Dictatorship attains the new minimum by letting workers choose to remain unmatched and, when needed, finding a stable matching on a fixed tree in the final stage. If we instead require individual rationality on the full domain, the minimum worst-case number of blocking pairs is $(m-1)(n-1)$, attained by a mechanism that finds a stable matching on a fixed spanning tree of worker--firm pairs. Without individual rationality, the minimum worst-case share of blocking pairs is at most one-half and can be much smaller when the sides differ in size. With individual rationality, that share is $(1-1/m)(1-1/n)$, close to one whenever both sides are large. This minimum depends on the coalition requirement: with individual rationality, some strategy-proof mechanisms guarantee strictly fewer blocking pairs (Section~\ref{sec:conclusion}).

\paragraph{Related literature.} Stability is also incompatible with nonbossiness alone \citep{kojima2010nonbossy}, and the incompatibility persists under a weaker stability requirement \citep{kongo2013nonbossy}. One response is to restrict the preference domain \citep{alcalde1994top}; another is to compare mechanisms by their vulnerability to manipulation \citep{pathak2013school,chen2016manipulability}. Weak group strategy-proofness for the proposing side extends to many-to-one matching \citep{martinez2004group} and to matching with contracts \citep{hatfield2009group}, and \citet{barbera2016group} identify when individual strategy-proofness implies the weak or strong form in private-good economies. We retain the full preference domain, impose weak group strategy-proofness on both sides, and measure departures from stability by counting blocking pairs.

For a $3\times 3$ market in which every partner is acceptable, \citet[Result~2 and Algorithm~2]{sugano2025minimizing} finds that the minimum worst-case count is two blocking pairs when mechanisms return a single matching and are individually strategy-proof on both sides. For larger balanced markets, the construction in \citet[Algorithm~3]{sugano2025minimizing} lets one agent at a time choose a favorite remaining partner, following an order over both sides, then selects a stable matching for the final two-by-two market. Serial Pair Dictatorship instead processes successive pairs of workers from the start. We derive the exact minimax bound under weak group strategy-proofness at every market size, including unequal sides.

In priority-based allocation, only applicants report preferences. \citet{abdulkadiroglu2020efficiency} show that top trading cycles is minimal by set inclusion of justified-envy instances among Pareto-efficient and strategy-proof mechanisms in one-to-one markets. \citet{dogan2022robust} extend this result to a broader class of stability comparisons, while \citet{dogan2021minimally} study the instability of Pareto improvements over deferred acceptance. These pointwise comparisons differ from our minimax criterion: we minimize the largest blocking-pair count across profiles when both sides report preferences.

In house allocation, individual strategy-proofness and nonbossiness together are equivalent to strong group strategy-proofness \citep[Lemma~1]{papai2000strategyproof}. \citet[Proposition~1]{root2020incentives} establish this equivalence and its link to Maskin monotonicity \citep{maskin1999nash} for constrained allocation; see also \citet{takamiya2001coalition} for the Shapley--Scarf housing market. \citet{bade2023royal} characterize efficient strongly group strategy-proof mechanisms in balanced two-sided matching under gender-neutrality, a symmetry condition on continuation mechanisms. Their steps select one agent from each side, rather than a same-side pair. Our lower bound does not require efficiency or symmetry, or restrict which matchings the mechanism may select.

\begin{samepage}
\section{Model}\label{sec:model}

There are $m$ workers $\mathcal W=\{w_1,\dots,w_m\}$ and $n$ one-position firms $\mathcal F=\{f_1,\dots,f_n\}$. We assume that the number of firms is at least the number of workers, that is, $1\le m\le n$. This is without loss of generality, since the two sides can be relabeled. Let $N=\mathcal W\cup\mathcal F$ and let $O(v)$ be the set of agents on the side opposite $v$. Each agent's preference $\pref_v$ is a strict ranking of $O(v)\cup\{v\}$, where $v$ denotes the \emph{outside option} of remaining unmatched. Write $x\succeq_v y$ if $x\succ_v y$ or $x=y$. A partner $x$ is \emph{acceptable} to $v$ if $x\succ_v v$; a pair is \emph{mutually acceptable} if each finds the other acceptable. The \emph{full domain} $\cP$ contains all profiles $\pref=(\pref_v)_{v\in N}$. Its \emph{complete-acceptance domain} $\cPc$ consists of the profiles at which every agent ranks every potential partner above their outside option. For $A\subseteq N$, write $\pref_A$ and $\pref_{-A}$ for the orders of agents in and outside $A$.
\end{samepage}

A \emph{matching} $\mu$ assigns each agent $v$ either a partner on the opposite side or their outside option. Formally, $\mu:N\to N$ satisfies $\mu(v)\in O(v)\cup\{v\}$ and $\mu(\mu(v))=v$. A matching is \emph{perfect} if it matches every agent. A pair $(w,f)$ \emph{blocks} $\mu$ at $\pref$ if $f\succ_w\mu(w)$ and $w\succ_f\mu(f)$. An agent $v$ \emph{blocks alone} if $v\succ_v\mu(v)$.

\begin{samepage}
We count blocking pairs by $B_{\mathrm{pair}}(\pref,\mu)$ and count both kinds of blocks by
\[
B(\pref,\mu)=B_{\mathrm{pair}}(\pref,\mu)+\bigl|\{v\in N:\ v\succ_v\mu(v)\}\bigr|.
\]
A matching is \emph{individually rational} at $\pref$ if no agent blocks alone, and \emph{stable} at $\pref$ if $B(\pref,\mu)=0$. On $\cPc$, no one blocks alone, so $B=B_{\mathrm{pair}}$.
\end{samepage}

A \emph{mechanism} $\phi$ on $\cP$ or $\cPc$ assigns a single matching $\phi(\pref)$ to each profile $\pref$ in its domain; write $\phi_v(\pref)=\phi(\pref)(v)$ for the assignment of $v$. The domain is $\cP$ unless specified otherwise. A mechanism is \emph{perfect} or \emph{individually rational} if its outcome has that property at every profile. We require individual rationality only in Section~\ref{sec:ir}. We compare mechanisms under the following incentive requirements.

\begin{definition}
A mechanism $\phi$ is \emph{weakly group strategy-proof} if there are no profile $\pref$, nonempty coalition $A\subseteq N$, and reports $\pref_A'$ such that $\phi_v(\pref_A',\pref_{-A})\succ_v\phi_v(\pref)$ for every $v\in A$. It is \emph{strongly group strategy-proof} if there are no profile $\pref$, nonempty coalition $A\subseteq N$, and reports $\pref_A'$ such that $\phi_v(\pref_A',\pref_{-A}) \succeq_v \phi_v(\pref)$ for every $v\in A$ and $\phi_v(\pref_A',\pref_{-A}) \succ_v \phi_v(\pref)$ for some $v\in A$. It is \emph{strategy-proof} if no agent can benefit by changing only their own report. It is \emph{nonbossy} if an agent who changes only their own report without changing their own assignment leaves the entire matching unchanged.
\end{definition}

A coalition may include agents from both sides and need not change every member's report. Strong group strategy-proofness implies weak group strategy-proofness, which in turn implies strategy-proofness. For mechanisms on $\cPc$, we consider only true profiles and misreports in $\cPc$.

For each count, take its worst case over profiles and minimize over weakly group strategy-proof mechanisms $\phi$, which may leave agents unmatched:
\[
b^{\mathrm{pair}}_{m,n}=\min_\phi\ \max_{\pref\in\cP} B_{\mathrm{pair}}(\pref,\phi(\pref)),\qquad
b_{m,n}=\min_\phi\ \max_{\pref\in\cP} B(\pref,\phi(\pref)).
\]
\begin{samepage}
\section{Minimizing blocking pairs}\label{sec:results}

This section derives the minimum worst-case number of blocking pairs, $b^{\mathrm{pair}}_{m,n}$. It counts only blocking pairs and not agents who block alone. We first describe the mechanism that attains it. Instead of letting workers choose one at a time, as in serial dictatorship, it lets them choose two at a time, so that a firm wanted by both workers in a stage decides between them.

\paragraph{Serial Pair Dictatorship.} To define the mechanism $\phi^\star$, fix the worker order $w_1,\dots,w_m$ before reports. In each successive pair, both workers name their favorite unassigned firm. If they name different firms, each gets their choice. Otherwise the named firm takes the worker it ranks higher, and the other worker gets their favorite among the other unassigned firms. Remove assigned firms after each stage. A final unpaired worker gets their favorite unassigned firm. The mechanism ignores the position of the outside option and matches every worker.

The next theorem shows that no weakly group strategy-proof mechanism has a smaller worst-case count than Serial Pair Dictatorship, whether or not agents may find partners unacceptable.
\end{samepage}

\begin{samepage}
\begin{theorem}\label{thm:main}
Without requiring individual rationality, the minimum worst-case number of blocking pairs over weakly group strategy-proof mechanisms is the same on the full domain $\cP$ and on the complete-acceptance domain $\cPc$, namely
\[
b^{\mathrm{pair}}_{m,n}=\floor{\frac{(m-1)^2}{2}}.
\]
Serial Pair Dictatorship $\phi^\star$ attains this minimum and is strongly group strategy-proof on both domains.
\end{theorem}
\end{samepage}

Serial dictatorship, with workers choosing one at a time, has a worst-case count of $\binom m2$. Under Serial Pair Dictatorship, a worker can form a blocking pair only with a firm assigned before their own stage. Thus two matched pairs contribute at most one blocking pair if formed in different stages, and none if formed in the same stage. Since $\floor{(m-1)^2/2}=\binom m2-\floor{m/2}$, pairing workers reduces the worst-case count by exactly $\floor{m/2}$ relative to serial dictatorship, one for each stage with two workers. As the smaller side grows, the minimum is asymptotic to $m^2/2$. Its share of all $mn$ worker--firm pairs is about $m/(2n)$: roughly one-half when the sides are equal and smaller when they are unequal. Appendix~\ref{app:upper} proves the upper bound. Appendix~\ref{sec:lower} establishes the lower bound for balanced markets, and Appendix~\ref{app:pairs} extends it to unequal sides.

\subsection{Efficiency with complete acceptance}

On $\cPc$, a matching $\mu$ is \emph{Pareto efficient for $A\subseteq N$} at $\pref$ if there is no matching $\mu'$ such that $\mu'(v)\succeq_v\mu(v)$ for all $v\in A$ and $\mu'(v)\succ_v\mu(v)$ for some $v\in A$. Joint Pareto efficiency takes $A=N$; efficiency for one side places no condition on the other side. A mechanism has the property if its outcome does at every profile.

Serial Pair Dictatorship gives each worker their favorite firm among those still available to them, so it is natural to ask whether its outcome is efficient. The next proposition shows that it is efficient for workers, and hence for all agents jointly, whenever every agent ranks all partners above being unmatched.

\begin{proposition}\label{prop:efficient}
On the complete-acceptance domain $\cPc$, Serial Pair Dictatorship is Pareto efficient for workers and therefore jointly Pareto efficient.
\end{proposition}

The lower bound in Theorem~\ref{thm:main} applies to every weakly group strategy-proof mechanism. Combined with Proposition~\ref{prop:efficient}, it shows that these efficiency requirements can be imposed at no cost in the worst case.

\begin{corollary}\label{cor:efficient}
On $\cPc$, the minimum worst-case number of blocking pairs over weakly group strategy-proof mechanisms remains $\floor{(m-1)^2/2}$ if we require Pareto efficiency for workers, joint Pareto efficiency, or both.
\end{corollary}

Complete acceptance matters: if everyone prefers being unmatched, dropping any pair assigned by Serial Pair Dictatorship benefits both members without affecting anyone else. Efficiency cannot be required for both sides at once, even in a balanced market. In a two-by-two market with complete acceptance, let both workers prefer one perfect matching and both firms prefer the other. Then the workers' favorite is not efficient for firms, the firms' favorite is not efficient for workers, and completing any partial matching benefits both sides. Appendix~\ref{app:efficient} proves Proposition~\ref{prop:efficient} and Corollary~\ref{cor:efficient}.

Efficiency for firms behaves differently. In a balanced market, interchanging the roles of workers and firms in Serial Pair Dictatorship gives a mechanism that is Pareto efficient for firms and attains the same minimum, so Corollary~\ref{cor:efficient} also holds with firms in place of workers. When firms outnumber workers, however, requiring Pareto efficiency for firms can strictly raise the minimum. Let $m=2$ and $n=3$, so that the minimum in Theorem~\ref{thm:main} is zero. Suppose every partner is acceptable, $w_1$ ranks $f_1\succ f_3\succ f_2$, $w_2$ ranks $f_2\succ f_3\succ f_1$, $f_1$ prefers $w_2$ to $w_1$, and $f_2$ prefers $w_1$ to $w_2$. The only stable matching pairs $w_1$ with $f_1$ and $w_2$ with $f_2$: each worker then receives their first choice, and in every other matching some worker prefers a firm that is unmatched. Firms $f_1$ and $f_2$ both gain by exchanging their workers, so no matching that is Pareto efficient for firms is stable at this profile. Every mechanism that is Pareto efficient for firms therefore has a blocking pair at this profile.

\section{Outside options}\label{sec:ext}

Section~\ref{sec:results} counts only blocking pairs. For that count the position of the outside option does not matter: the minimum is the same on $\cP$ and $\cPc$, and Serial Pair Dictatorship ignores the outside option, matching every worker even to a firm that worker finds unacceptable. A matching can also fail to be stable because a matched agent prefers being unmatched. This section accounts for such instability in two ways. Section~\ref{sec:alone} keeps the requirements of Section~\ref{sec:results} and counts agents who block alone along with blocking pairs. Section~\ref{sec:ir} instead requires individual rationality, so that no agent blocks alone, and again counts blocking pairs. Both results use the following construction.

\paragraph{Stable matching on a fixed tree.} Before agents report, fix a spanning tree $T$: a set of worker--firm pairs that connects all agents in the market (or in the final stage under consideration) and contains no cycle. At each profile, retain only the mutually acceptable edges of $T$. While an edge remains, match a worker and a firm who rank each other first among their remaining neighbors in the tree, then remove both agents and their incident edges. Such a pair always exists when a forest has at least one edge. Any agents left over are unmatched. The resulting matching is the unique one that uses only mutually acceptable edges of $T$ and is not blocked by any of them. The fixed-tree mechanism specializes the stable coalition-formation mechanism of \citet{papai2004uniquestability} to single agents and worker--firm pairs along the tree. See also \citet[Lemma~10]{allman2026signaling} for uniqueness on trees. Appendix~\ref{app:tree} gives a direct proof.

No edge of the tree blocks the resulting matching, so blocking pairs can arise only off the tree. Section~\ref{sec:alone} applies the construction to the last workers, and Section~\ref{sec:ir} applies it to the whole market.

\subsection{Counting pairs and agents who block alone}\label{sec:alone}

Because Serial Pair Dictatorship ignores the outside option, every agent it matches may block alone. We therefore modify it in two ways: workers may choose to remain unmatched, and, when needed, the last one or two workers are matched by the fixed-tree mechanism.

The variant $\phi^\circ$ keeps the worker order but sets aside the last two workers if $m=n$ (one if $m=1$), or the last worker if $m<n$ and $m$ is odd. Process the other workers as in Serial Pair Dictatorship, including a final singleton if needed, but include staying unmatched among their options at every choice, including after a firm chooses the other worker. Firms, however, cannot refuse a worker in these stages: a firm named by only one worker is matched to that worker, and a firm named by both workers takes the one it ranks higher, even if it prefers being unmatched to that worker.

Run the fixed-tree mechanism on the workers set aside and the unassigned firms, if there are any workers set aside. Fix one tree in advance for each possible set of unassigned firms. With one worker, the tree joins that worker to every remaining firm. Appendix~\ref{app:alone} gives the details.

The next theorem shows that this variant is optimal when agents who block alone are counted.

\begin{theorem}\label{thm:alone}
On the full domain $\cP$, without requiring individual rationality, the minimum worst-case value of $B$ (the sum of the number of blocking pairs and the number of agents who block alone) over weakly group strategy-proof mechanisms is
\[
b_{m,n}=\begin{cases}
\floor{(m^2-1)/2} & \text{if } m=n,\\[2pt]
\floor{m^2/2} & \text{if } m<n.
\end{cases}
\]
The strongly group strategy-proof variant $\phi^\circ$ attains this minimum.
\end{theorem}

Under $\phi^\circ$, only firms matched outside the fixed-tree procedure can block alone. The difference $b_{m,n}-b^{\mathrm{pair}}_{m,n}$ is $m$ when $m<n$ and $m$ is even, and $m-1$ otherwise.

\subsection{Imposing individual rationality}\label{sec:ir}

Individual rationality rules out agents who block alone, so $B=B_{\mathrm{pair}}$. It also rules out Serial Pair Dictatorship and its variant, which may assign an agent a partner they find unacceptable. The next theorem shows that the fixed-tree mechanism on the whole market is then optimal, although its worst case is much larger.

\begin{theorem}\label{thm:ext}
On the full domain $\cP$, the minimum worst-case number of blocking pairs over weakly group strategy-proof, individually rational mechanisms is $(m-1)(n-1)$. For any spanning tree $T$ on the whole market, the fixed-tree mechanism on $T$ attains this minimum and is strongly group strategy-proof and individually rational.
\end{theorem}

The fixed-tree mechanism supplies the upper bound: the tree contains $m+n-1$ of the $mn$ worker--firm pairs, and only pairs outside it can block. The lower bound holds for every weakly group strategy-proof and individually rational mechanism. Equivalently, among mechanisms satisfying both requirements, the largest possible minimum number of nonblocking worker--firm pairs across preference profiles is $m+n-1$. Since stability requires individual rationality, a weakly group strategy-proof mechanism on the full domain can guarantee stability exactly when one side has a single agent. Table~\ref{tab:ext} compares the three guarantees.

\begin{table}[H]
\centering
\small
\renewcommand{\arraystretch}{1.5}
\begin{tabular}{lll}
\toprule
Instability measure & Required properties & Minimum worst-case count\\
\midrule
Blocking pairs ($B_{\mathrm{pair}}$) & Weak GSP & $\floor{(m-1)^2/2}$\\
Pairs and agents who block alone ($B$) & Weak GSP & $\floor{(m^2-1)/2}$ if $m=n$; $\floor{m^2/2}$ if $m<n$\\
Blocking pairs ($B=B_{\mathrm{pair}}$) & Weak GSP and IR & $(m-1)(n-1)$\\
\bottomrule
\end{tabular}
\caption{Worst-case guarantees in Theorems~\ref{thm:main}, \ref{thm:alone}, and~\ref{thm:ext}, with $m$ workers and $n\ge m$ firms. All minima are attained by strongly group strategy-proof mechanisms on the full domain; the first is unchanged on $\cPc$. GSP denotes group strategy-proofness and IR denotes individual rationality.}
\label{tab:ext}
\end{table}

\section{Conclusion}\label{sec:conclusion}

Pairing workers reduces the worst-case number of blocking pairs relative to serial dictatorship by an amount linear in the number of workers, but the minimum worst-case count still grows quadratically in the size of the smaller side even under weak group strategy-proofness. With complete acceptance, requiring Pareto efficiency for workers and for all agents jointly does not increase the minimum, whereas requiring it for firms can when firms outnumber workers. On the full domain, counting agents who would rather be unmatched raises the minimum by at most the size of the smaller side. Without individual rationality, the pair-only minimum depends only on the size of the smaller side. Requiring individual rationality makes it grow linearly in the size of the larger side when the smaller side is fixed at two or more agents.

The two coalition requirements differ. Strong group strategy-proofness is equivalent to strategy-proofness together with nonbossiness (Lemma~\ref{lem:equiv}), whereas weak group strategy-proofness permits bossy mechanisms. For instance, Serial Pair Dictatorship remains weakly group strategy-proof if the workers called at each stage depend on the reports of agents already assigned, but an assigned firm can then change other agents' assignments without changing its own. Yet each minimum in Table~\ref{tab:ext} is attained by a strongly group strategy-proof mechanism, so allowing bossiness does not reduce instability in the worst case.

How much of the remaining instability is due to the coalition requirement? With individual rationality, it matters: for $4\le m\le n$ with $n\ge6$, a deterministic mechanism that is strategy-proof and individually rational guarantees at most $(m-1)(n-1)-1$ blocking pairs. It splits the market into two blocks and runs a fixed-tree mechanism in each, choosing between two fixed trees in one block from the reports in the other. Without individual rationality, the question remains open. With complete acceptance, weak group strategy-proofness and individual strategy-proofness yield the same pair-only minimum in the three-by-three market \citep{sugano2025minimizing}. Does the minimum under individual strategy-proofness on both sides still grow quadratically in larger balanced markets with complete acceptance?

\clearpage
\appendix

\section{Proof of the upper bound in Theorem~\ref{thm:main}}\label{app:upper}

\begin{proof}[Proof that $\phi^\star$ is strongly group strategy-proof]
The mechanism uses only agents' rankings of their potential partners. Every worker is matched at every profile, so the relevant comparisons for workers are between firms. A firm's report is used only in a stage in which both workers choose this firm, and the firm is then matched to one of the two whatever it reports, so the comparisons that matter for a firm are between workers. The argument below therefore applies on all of $\cP$, and Lemma~\ref{lem:equiv} applies on $\cP$.

\emph{Workers.} Consider a worker $w$ in a stage with a second worker $w'$, and let $f$ be the favorite firm of $w'$ among those available at the start of the stage. The mechanism gives $w$ their favorite of the available firms, excluding $f$ only if $f$ prefers $w'$ to $w$. This menu does not depend on $w$'s report, so $w$ cannot gain by misreporting. Moreover, $w'$ is matched to $f$ unless $w$ is matched to $f$. Hence, if a change in the report of $w$ leaves their partner unchanged, it leaves the partner of $w'$ unchanged, and then the set of remaining firms and all later stages are unchanged. Earlier stages do not depend on their report. A worker who is alone in their stage chooses last, from a menu that does not depend on their report, so they cannot gain, and the stage is last, so keeping the same partner keeps the entire matching unchanged.

\emph{Firms.} The report of a firm $f$ is used at most once, in the first stage in which the two workers have $f$ as their common favorite; before that stage the procedure does not depend on its report. If there is no such stage, its report does not affect the outcome. If there is one, the firm is matched in that stage to the worker it ranks higher among the two, so the firm cannot gain by misreporting, and if two reports give it the same worker they give the same outcome in that stage and in all later stages.

Thus $\phi^\star$ is strategy-proof and nonbossy, and Lemma~\ref{lem:equiv} applies.
\end{proof}

\begin{proof}[Proof of the bound on blocking pairs and its sharpness]
Every worker is matched under $\phi^\star$, so a worker's comparisons are between firms. Call the pair of a worker and their partner a matched pair. Consider two matched pairs $(w,f)$ and $(w',f')$ formed in the same stage. If the workers named different firms, each gets their favorite and does not prefer the other firm to their assignment. If both named the same firm, relabel the pairs so that this firm is $f$. Then $w$ gets their favorite, and $f$ prefers $w$ to $w'$. So no pair blocks within a stage. Now take $(w,f)$ in an earlier stage than $(w',f')$. Then $f'$ was available when $w$ chose, and $f'$ is not the firm for which the earlier workers competed, because that firm was assigned in the earlier stage. Since $w$ receives their favorite available firm other than any firm lost in that stage, the worker prefers $f$ to $f'$. So $(w,f')$ does not block, and the two matched pairs can contribute at most the blocking pair $(w',f)$. For the same reason, a firm left unmatched was available to every worker and was never contested, so it blocks with no worker. There are $\binom m2$ pairs of matched pairs, of which $\floor{m/2}$ are formed in the same stage, which gives the upper bound.

The bound is attained even on $\cPc$. Let every worker rank the firms in the order $f_1,f_2,\dots,f_n$ and every firm rank the workers in the order $w_m,w_{m-1},\dots,w_1$, with every partner acceptable. In each two-worker stage $k$, both workers have $f_{2k-1}$ as their favorite remaining firm; the firm takes $w_{2k}$, and $w_{2k-1}$ is matched to $f_{2k}$. Every worker prefers each firm assigned in an earlier stage to their partner, and each of these firms prefers that worker to its assigned worker. Every pair of matched pairs from different stages therefore contributes exactly one blocking pair.
\end{proof}

\section{The balanced lower bound}\label{sec:lower}

We prove that every weakly group strategy-proof mechanism on the balanced complete-acceptance domain has a profile with at least $\binom n2-\floor{n/2}$ blocking pairs. Outputs need not be perfect. Weak group strategy-proofness rules out deviations that strictly benefit every coalition member. We first replace the mechanism by a perfect selector whose decisions at a named matching depend only on the upper sets at that matching. We then use signed sums to construct a selected matching and a forest of unresolved comparisons. Additional blocking pairs within its components give the bound.

\subsection{Two consequences of the incentive requirements}\label{sec:prelim}

Write $X_v=O(v)\cup\{v\}$, and for a report $P_v$ and an assignment $x\in X_v$ write
\[
U_v(P_v,x)=\{y\in X_v:y\succ_v x\}.
\]
For a matching $\mu$ we also write $U_v(P_v,\mu)=U_v(P_v,\mu(v))$. The vector of these strict upper sets at $\mu$ is its \emph{contour} at $P$. Whether a pair or an agent blocks $\mu$ depends only on this vector. The first two lemmas below record the strong incentive properties separately. The lower bound starts with Lemma~\ref{lem:weak-cut} and uses only weak group strategy-proofness.

\begin{lemma}[Monotonicity]\label{lem:mono}
Let $\phi$ be strategy-proof and nonbossy on $\cP$ or $\cPc$. If $\phi(P)=\mu$ and $U_v(P_v',\mu)\subseteq U_v(P_v,\mu)$ for all $v$, then $\phi(P')=\mu$.
\end{lemma}

\begin{proof}
Change one report at a time. Suppose agent $v$ changes their report from $P_v$ to $P_v'$ and their assignment from $\mu(v)$ to $x\ne\mu(v)$. If $x\succ_v'\mu(v)$, then the inclusion implies $x\succ_v\mu(v)$, so the change is profitable at the first profile. Otherwise $\mu(v)\succ_v' x$, so reversing the change is profitable at the second profile. Both contradict strategy-proofness. Nonbossiness then implies the matching does not change.
\end{proof}

\begin{lemma}[Strong group strategy-proofness]\label{lem:equiv}
On either $\cP$ or $\cPc$, a mechanism is strongly group strategy-proof if and only if it is strategy-proof and nonbossy.
\end{lemma}

\begin{proof}
Strong group strategy-proofness implies strategy-proofness. If agent $v$ changes the matching while keeping their assignment, some other agent $u$ strictly prefers one of their two assignments. In the direction of the change that benefits $u$, the coalition $\{u,v\}$ weakly gains and $u$ strictly gains; $u$ may keep reporting truthfully. Hence strong group strategy-proofness also implies nonbossiness.

Conversely, suppose a coalition moves the outcome from $\mu=\phi(P)$ to $\mu'=\phi(P_S',P_{-S})$ and all its members weakly prefer their new assignments, with at least one strict preference. At a third profile keep $P_{-S}$ and let each member $v$ of $S$ rank $\mu'(v)$ first and $\mu(v)$ second if they differ. On $\cPc$, if $\mu'(v)=v$, then $\mu(v)=v$ as well, and keep $P_v$; if only $\mu(v)=v$, retain the outside option last. The new upper set at $\mu'(v)$ is empty or unchanged. At $\mu(v)$ it is contained in the original upper set at $P_v$, since $\mu'(v)$ is preferred if the assignments differ, and the outside option, if required to be last, keeps its entire upper set. Lemma~\ref{lem:mono} therefore implies that the third profile selects both $\mu'$ and $\mu$, a contradiction.
\end{proof}

Lemma~\ref{lem:equiv} is known; see \citet{papai2000strategyproof} for house allocation and \citet[Proposition~1]{root2020incentives} for a general statement.

\begin{lemma}[Common upper sets]\label{lem:weak-cut}
Fix a nonempty set $A$ of agents, the reports outside $A$, and two permitted reports per agent in $A$. At each corner $b\in\{0,1\}^A$ let $Y_v(b)$ indicate that a weakly group strategy-proof mechanism assigns $v$ an element of $S_v$, where $S_v$ is an upper set under both of $v$'s reports. Then
\[
\sum_{b\in\{0,1\}^A}(-1)^{|b|}\prod_{v\in A}Y_v(b)=0.
\]
By linearity one may replace $Y_v$ by the indicator of one assignment if the two reports have the same strict upper set at that assignment.
\end{lemma}

\begin{proof}
Induct on $|A|$. The full alternating difference of a proper subproduct is zero: fix the unused coordinates and apply the induction hypothesis, or use the fact that the difference of a constant is zero. Thus the alternating differences of $\prod_{v\in A}(1-Y_v)$ and $\prod_{v\in A}Y_v$ agree up to sign. There cannot be both a corner where all indicators are zero and a corner where all are one. Moving from the first to the second would strictly benefit each reporter whose coordinate changes, since their set is upper in both reports. At least one reporter changes, so this contradicts weak group strategy-proofness. One of the two products is therefore identically zero. For the last claim, subtract the indicator of the strict upper set from the indicator of that set together with the named assignment.
\end{proof}

\begin{lemma}[Named-contour canonicalization]\label{lem:weak-canonical}
On either domain, a weakly group strategy-proof mechanism $\phi$ admits a selector $g$ with the following properties.
\begin{enumerate}[label=(\alph*),nosep]
\item At each $P$, some report profile $R$ satisfies $g(P)=\phi(R)$ and $U_v(P_v,g(P))=U_v(R_v,g(P))$ for every $v$.
\item If $g(P)=q$ and $P'$ has the same contour as $P$ at $q$, then $g(P')=q$.
\end{enumerate}
\end{lemma}

\begin{proof}
For each agent $v$, assignment $x\in X_v$, and attainable upper set $U$ at $x$, choose one representative report with that upper set. For fixed $P$, let $c_v(x)$ be the representative of $U_v(P_v,x)$. There is exactly one profile $R$ satisfying $R_v=c_v(\phi(R)(v))$ for every $v$. To count these profiles, sum over $R$ the product of the indicators of these equalities. For each $v$ the indicator equals
\[
\mathbf 1_{\{R_v=P_v\}}
+\sum_{x\in X_v}\mathbf 1_{\{\phi(R)(v)=x\}}
       \bigl(\mathbf 1_{\{R_v=c_v(x)\}}-\mathbf 1_{\{R_v=P_v\}}\bigr).
\]
Selecting the first term at every agent contributes one. Each other term fixes a nonempty set of reporters and one assignment per reporter. Their signed sum is a mixed difference of a product of singleton indicators; the two reports for each agent have the same upper set at that assignment. It vanishes by Lemma~\ref{lem:weak-cut}. This proves uniqueness. Take $g(P)=\phi(R)$ at the unique profile. The defining equations give (a). In (b) the same $R$ satisfies the same equations at $P'$, hence gives its outcome.
\end{proof}

Property (b) is equality of contours at the named outcome; it does not assert monotonicity or any incentive property of $g$. By (a), $g$ has no more blocking pairs or agents at $P$ than $\phi$ has at its associated $R$ (in fact the sets of blockers at these two outcomes coincide).

\begin{lemma}[Completion on $\cPc$]\label{lem:completion}
In a balanced market, complete each outcome of the selector in Lemma~\ref{lem:weak-canonical} by a fixed function of the partial matching, without removing any pair. The resulting perfect selector $h$ satisfies property (b) of that lemma, and its worst-case number of blocking pairs does not exceed $\phi$'s.
\end{lemma}

\begin{proof}
Completion weakly improves every agent on $\cPc$, so every pair blocking the completion blocks the partial matching. If two profiles have the same contour at the selected completed matching, they have the same contour at its underlying partial matching: originally matched agents keep their partners, and originally unmatched agents rank all partners above being unmatched at both profiles. Property (b) for $g$ then fixes the partial matching, hence its completion.
\end{proof}

\subsection{Adjacent comparisons and component compatibility}

For any selector with property (b), write $I_Q(P)=\mathbf 1_{\{h(P)=Q\}}$ for a named feasible matching $Q$. A \emph{cylinder} is specified by fixing the assignments of some agents; let $J(P)$ indicate that the selected matching satisfies the prescription. As $J$ is a sum of $I_Q$ over matching extensions of the prescription, changing the reports of prescribed agents while keeping their upper sets at the prescribed assignments fixed does not change $J$.

\begin{lemma}[Cancellation on a cylinder]\label{lem:cylinder-cancel}
Fix a selector with property (b), a cylinder, and a nonempty set $A$ of reporters. Each $v\in A$ has two reports differing only by an adjacent swap of outcomes $x_v,d_v$, and all other reports are fixed. If every feasible matching $Q$ with $Q(v)\in\{x_v,d_v\}$ for all $v\in A$ satisfies the cylinder prescription, then the alternating difference of $J$ over these reports is zero.
\end{lemma}

\begin{proof}
A matching $Q$ outside the cylinder assigns some $v\in A$ neither of the swapped names. The swap does not change its contour at $Q$, so $I_Q$ is independent of the corresponding coordinate and has zero alternating difference. Since $J$ equals one minus the sum of $I_Q$ over the matchings outside the cylinder, its alternating difference is zero.
\end{proof}

We next record two graph facts used in the cylinder argument. They allow $q$ to be partial. Let $G$ be a set of worker--firm edges not in $q$, and call an agent \emph{active} if incident to $G$. A \emph{label} is a matched pair of $q$ or an unmatched agent. Contract the edges of $q$ in $q\cup G$ and direct each edge of $G$ from its worker's label to its firm's label. A component refers to a connected component when directions are ignored. A label is a \emph{source} if it has no incoming edges and a \emph{sink} if it has no outgoing edges. Because each edge of $G$ is directed from its worker's label to its firm's label, the firm of a matched source and the worker of a matched sink are inactive. For a matching $Q$, an agent \emph{moves} if $Q(v)\ne q(v)$.

\begin{lemma}[Pointers]\label{lem:pointer}
In a nontrivial component of $q\cup G$, suppose each agent other than an optional inactive root has a pointer to a neighbor. Suppose pointers never reciprocate, and each pointer leads to an active agent or to the root. Let every active agent designate a neighbor along $G$, choosing the pointer's destination if the pointer uses $G$. Consider a matching $Q$ assigning each active agent either $q(v)$ or their designated neighbor.
\begin{enumerate}[label=(\alph*),nosep]
\item If an active agent moves, their pointer's destination moves or is the inactive root.
\item If an active agent and their pointer's destination both move and the latter is active, exactly one of their pointers uses an edge of $q$.
\end{enumerate}
\end{lemma}

\begin{proof}
For (a), a move displaces the agent's former partner if the pointer follows $q$, and gives the pointer's destination a new partner if it follows $G$. For (b), two consecutive pointers using $q$ would reciprocate since $q$ is a matching. If both use $G$ then the two agents move to their designated neighbors, and reciprocity of the matching $Q$ would again force their pointers to reciprocate.
\end{proof}

\begin{lemma}[Cyclic component compatibility]\label{lem:cyclic-compatibility}
Suppose the directed contraction is acyclic. In a component of $q\cup G$ containing an undirected cycle, one can designate one neighbor along $G$ for each active agent so that every matching assigning the active agents either their assignments in $q$ or their designated neighbors agrees with $q$ throughout the component.
\end{lemma}

\begin{proof}
Direct a simple cycle of the physical graph $q\cup G$, point along the cycle, and point every other agent one step closer to it. The pointers never reciprocate and lead to active agents: a vertex on the cycle or in the interior of such a path has at least two neighbors, while an inactive vertex has at most one. Use the designations from Lemma~\ref{lem:pointer}. A move forces moves along the pointers and around the entire cycle. The cycle would then alternate edges of $G$ and $q$. Its $G$ steps start either all at workers or all at firms, so contraction gives a directed cycle in one of the two orientations, a contradiction. All active agents keep their assignments. Every label in the component has an active agent, which either pins its matched pair or pins its unmatched status.
\end{proof}

\begin{lemma}[Path promotion compatibility]\label{lem:promotion-compatibility}
Suppose the undirected contraction of a nontrivial component is a tree. Fix a directed path from a source $s$ to a sink $t$. If $s$ is matched, let $v$ be its firm and let $x$ be a worker in that component at a label other than $s,t$. Alternatively, if $t$ is matched, let $v$ be its worker and let $x$ be a firm at a label other than $s,t$. Then one can designate neighbors along $G$ for the active agents so that any matching assigning each active agent either their assignment in $q$ or their designation, and assigning $v$ either $q(v)$ or $x$, agrees with $q$ throughout the component.
\end{lemma}

\begin{proof}
The physical graph $q\cup G$ in this component is a tree. Remove its matching edges and retain the edge-bearing pieces of $G$. Joining these pieces by the matching edges whose two endpoints are active gives a tree of pieces. The successive $G$ edges of the directed path lie in different pieces: interior path labels link their consecutive pieces by matching edges, and revisiting a piece would give a cycle. In each path piece choose its path edge as root. In every other piece choose as root an edge incident to the endpoint of its matching link to the parent piece toward the path. Let each active agent designate the neighbor toward the root in its piece, with the two root endpoints designating each other.

Only a root can be used as a changed pair: a move from $q$ uses a designated edge, and the other active endpoint must also designate back. No off-path root can be used. In a piece adjoining the path, using its root displaces the old partner of its attaching endpoint in the parent piece. That parent endpoint is not on the path root: partners of path-root endpoints are on adjoining path roots or are inactive or absent at the two ends of the path. The parent endpoint therefore cannot move. The same argument applies outward along the tree of pieces once the parent's root is ruled out. On the path itself a change at any root displaces the mate at the next or previous root at every interior label, so either none or all of the path roots are used.

If none are used, the active agents retain their assignments and pin the whole component. If all are used, the promoting reporter $v$ has lost their old partner. They cannot receive $x$ either: at an interior path label the opposite-side agent $x$ is already assigned along the path; away from the path the label is pinned by an unchanged active member. The exclusions of $s,t$ ensure these cases exhaust the possible labels of $x$. This contradicts $Q(v)\in\{q(v),x\}$.
\end{proof}

\subsection{A selected forest of comparisons}

Number workers and firms in their fixed label orders; \emph{earlier} means smaller index on the relevant side. Give each endpoint of each edge of $E=\mathcal W\times\mathcal F$ its own flag in $\{0,1\}$. At flag profile $\theta$, each agent ranks the partners with flag $1$ in label order, then those with flag $0$ in reverse label order, then the outside option. Write $P^\theta$ for the resulting profile.

\begin{lemma}[Flag comparisons]\label{lem:flags}
If $x$ precedes $y$ in the reference order, the flag ballot ranks $x$ above $y$ if and only if the flag of $x$ is $1$.
\end{lemma}

\begin{proof}
A flag-$1$ name precedes both later flag-$1$ names and all flag-$0$ names. A flag-$0$ name follows both later flag-$0$ names and all flag-$1$ names.
\end{proof}

For a perfect named matching $q$, write $\hf_i=q(w_i)$. An off-matching edge $(w_i,\hf_j)$ is \emph{visible} at an endpoint if that endpoint's alternative on the edge is earlier than its assigned partner, and \emph{doubly visible} if it is visible at both endpoints. Thus a doubly visible edge has $i<j$ and $\hf_j$ earlier than $\hf_i$. Call an endpoint of a matching edge \emph{low} if its flag on that matching edge is $0$.

\begin{lemma}[A selected forest]\label{lem:weak-forest}
Let $h$ be a perfect selector on $\cPc$ with property (b) of Lemma~\ref{lem:weak-canonical}. There are a matching $q$, a profile $P$ with $h(P)=q$, and a set $G$ of doubly visible off-matching edges with the following properties.
\begin{enumerate}[label=(\alph*),nosep]
\item The contraction of $q$ in $q\cup G$ is a forest. Orient it from workers to firms as above.
\item The contour of $P$ at $q$ contains the contour of a flag profile in which each matching edge has a low endpoint and each off-matching edge outside $G$ has both flags equal to $1$.
\item For every directed source-to-sink path $s\to\cdots\to t$, the contour contains $(\hf_s,w_j)$ and $(w_t,\hf_j)$ for every other label $j$ in that component. Here $(v,x)$ in the contour means $x\in U_v(P_v,q)$.
\end{enumerate}
\end{lemma}

\begin{proof}
\emph{Signed expansion.} Give the endpoint flags of an edge the signed weight $\Dz$ with values $(-1,1,1,0)$ on $(00,01,10,11)$, and put
\[
  \omega(\theta)=\prod_{(w,f)\in E}\Dz\bigl(\theta_w(f),\theta_f(w)\bigr).
\]
The weights $\omega$ sum to one. Let $D_1(a,b)=(-1)^{a+b}$, so $\Dz=\delta_{11}-D_1$ where $\delta_{11}$ is unit mass at $11$. Integrate $\sum_q I_q(P^\theta)=1$ against $\omega$. In the contribution of each named $q$, expand this identity for $\Dz$ on every edge outside $q$. A term is now indexed by $q$ and any subset $G\subseteq E\setminus q$: use $-D_1$ on $G$, $\delta_{11}$ on the other off-matching edges, and $\Dz$ on $q$. In particular no visibility or acyclicity condition has yet been imposed.

A component $T$ of $q\cup G$ specifies its own matching edges and $G$ edges. The signed weight and report map in the term factor across these components: within $T$ assign the indicated signed weights to the flags on its matching and $G$ edges, and set all its other endpoint flags, including flags of partners outside the component, to $1$. Denote this signed local report measure by $L_T$. Its definition depends only on the named component and the fixed label orders. Thus the expansion so far is
\[
\sum_{q,G}\Bigl(\bigotimes_{T\text{ of }q\cup G}L_T\Bigr)[I_q]=1,
\]
where brackets denote evaluation by a signed measure.

\emph{Local replacements.} For each component choose a new measure $L_T'$ as follows. Use zero if it contains an edge of $G$ not doubly visible, or if its undirected contraction is cyclic. Otherwise keep the same signed flag weights. Starting from the raw upper sets at its matching assignments, for each directed source-to-sink path $s\to\cdots\to t$ in the component and each label $j\ne s,t$ in it, add $w_j$ to the upper set of $\hf_s$ and $\hf_j$ to the upper set of $w_t$. Take the additions in a fixed order, skipping a membership already present, and realize the resulting upper sets by strict reports. A singleton component needs no change. These choices are local to the component. We show that replacing $\prod_T L_T$ by $\prod_T L_T'$ throughout the signed expansion leaves the sum equal to one.

\emph{Resumming the exterior.} Expand the product using $L_T'=L_T+(L_T'-L_T)$. The term with no differences is the original sum. In any other term, fix the collection of components whose difference is used, including their physical agents, matching edges, and $G$ edges. Such marked components have disjoint agents. Every perfect matching of the remaining agents and every subset of its off-matching edges gives a legitimate extension of these fixed components, with all boundary flags $11$. The unmarked factors are the original measures, with no restrictions on their components. For each exterior matching, summing over its off-matching subsets restores $\delta_{11}-D_1=\Dz$ on all exterior edges; the exterior matching edges already have weight $\Dz$. The exterior report measure after this sum therefore does not depend on the exterior matching. The marked factors also do not depend on that matching. Summing $I_q$ over these completions now gives the cylinder $J$ specifying all marked matching edges. It remains to show that for each fixed exterior report profile and nonempty collection $\mathcal T$ of marked components,
\[
\Bigl(\bigotimes_{T\in\mathcal T}(L_T'-L_T)\Bigr)[J]=0.
\]

\emph{Cancelling the marked differences.} If a marked component has a $G$ half-edge invisible at its endpoint, its difference is $-L_T$. Toggling that endpoint's flag preserves its upper set at its prescribed assignment by Lemma~\ref{lem:flags}. Thus it preserves $J$ and reverses the sign, cancelling the term.

In all other marked components every edge of $G$ is doubly visible. Their directed contractions are acyclic, since each edge points from a smaller to a larger worker index. In a cyclic component the measure difference is again $-L_T$; choose the designations of Lemma~\ref{lem:cyclic-compatibility}. In a tree component telescope its measure difference into one addition at a time. The promoting agent is inactive, so whether an addition is needed is independent of all $G$ flags after the matching flags are fixed. Changes of representative that leave the upper sets at the prescribed matching unchanged have no effect on $J$. For an individual addition, take the designations of Lemma~\ref{lem:promotion-compatibility}.

Fix the matching flags and all undesignated flags in each marked component, and take one term in each tree telescope. At an active agent the designated flag controls just the membership of the designated neighbor in the upper set at the prescribed assignment. Realize its two reports by swapping that neighbor and the prescribed assignment in adjacent positions, leaving all other upper comparisons unchanged. The addition at a promoting agent is realized by the analogous adjacent swap. These representatives can be used simultaneously: the marked agents are distinct and $J$ depends on their reports only through the upper sets at the prescribed assignments. With the fixed weights removed the resulting sum is the alternating difference on this cube. A feasible matching giving every reporter one of their two swapped assignments must retain every marked component by the corresponding compatibility lemma. Lemma~\ref{lem:cylinder-cancel} makes the difference zero. Restoring the fixed coordinates and signs proves that every group with a marked factor vanishes.

The replaced sum is therefore one. Some remaining term and some flag realization contribute nonzero weight at a selected matching $q$. On its matching edges $\Dz(1,1)=0$; its off-matching edges outside $G$ are fixed at $11$. The surviving components are forests and their additions give (c). This proves all three claims.
\end{proof}

\subsection{Counting blocking pairs}

Let $q,P,G$ be as in Lemma~\ref{lem:weak-forest}. By the flag rule, every low agent desires every alternative along an off-matching edge outside $G$: an earlier name has flag $1$, while a later name is preferred to the low assigned partner. Promotions only add such comparisons. For two labels $i<j$, call them inverted if $\hf_j$ is earlier than $\hf_i$ and aligned otherwise. In the inverted case the forward pair $(w_i,\hf_j)$ is doubly visible and blocks unless it belongs to $G$. In the aligned case $\hf_j$ desires $w_i$ and $w_j$ desires $\hf_i$, since these alternatives are earlier and neither cross edge is in $G$. At least one of $w_i,\hf_i$ is low, so at least one of $(w_i,\hf_j)$ and $(w_j,\hf_i)$ blocks. Reserve one blocker for each of these label pairs, except for the inverted pairs whose forward edge is in $G$. This gives $\binom n2-|G|$ distinct reserved pairs.

\begin{lemma}[Blocking pairs within a component]\label{lem:balanced-component}
Consider a tree component of the directed contraction consisting only of matched labels. Suppose each matching edge has a low endpoint, each low agent desires every alternative along an off-matching edge outside $G$, and all comparisons in Lemma~\ref{lem:weak-forest}(c) hold within the component. If at most one pair per two labels is reserved, and for inverted labels only the forward pair is eligible to be reserved, a component of $L$ labels contains at least $\ceil{L/2}-1$ unreserved blocking pairs outside $G$.
\end{lemma}

\begin{proof}
There is nothing to count for $L\le2$. A directed path between two matched labels goes forward in worker order and backward in firm order, so the endpoints are inverted. A reverse pair, joining the later worker to the earlier label's firm, is unreserved and outside $G$.

For each internal label choose a directed source-to-sink path through it. If its worker is low, this worker and the source's firm form a reverse blocking pair: the firm was promoted to prefer that worker. Otherwise its firm is low, and the sink's worker was promoted to prefer that firm. Each internal label contributes a distinct pair.

Join sources and sinks in a bipartite graph when a directed path connects them. This graph is connected: for each label the sources reaching it and the sinks it reaches form a connected complete bipartite subgraph, and the subgraphs of any two adjacent labels overlap. Call a source bad if it reaches only one sink and its firm is not low; call a sink bad if only one source reaches it and its worker is not low. Each source--sink edge with neither endpoint bad gives a reverse blocker. A low inactive endpoint already desires the other name, and one that is not low receives the comparison by promotion along a path with a different opposite endpoint. If there are $\alpha$ bad sources and $\beta$ bad sinks, there are at least as many such edges as the number of sources and sinks minus $1+\alpha+\beta$, since the reachability graph is connected and each bad vertex has degree one.

Any two bad sources also contribute a blocker: their workers are low, their firms acquire the comparisons by promotion along paths to sinks, and neither cross edge lies in $G$. Both cross pairs block and at most one is reserved. Two bad sinks give the symmetric count. These pairs and the previous ones use disjoint categories of label pairs. In total this gives at least
\[
L-1-\alpha-\beta+\binom{\alpha}{2}+\binom{\beta}{2}\ \ge\ L-3,
\]
which is at least $\ceil{L/2}-1$ for $L\ge4$. If $L=3$ and there is an internal label, the first construction gives one pair. Otherwise the reachability graph is a two-edge path whose center is not bad. With $x$ bad leaves it gives $2-x+\binom{x}{2}\ge1$ additional pair. This covers $L=3$.
\end{proof}

Let $L_1,\dots,L_c$ be the component sizes, including singletons. Since $G$ has $n-c$ edges, the reserved pairs and Lemma~\ref{lem:balanced-component} give at least
\[
\binom n2-(n-c)+\sum_{\ell=1}^c\bigl(\ceil{L_\ell/2}-1\bigr)
=\binom n2-n+\sum_{\ell=1}^c\ceil{L_\ell/2}
\ \ge\ \binom n2-\floor{n/2}
\]
blocking pairs at the single profile $P$. By Lemmas~\ref{lem:weak-canonical} and~\ref{lem:completion}, the original weakly group strategy-proof mechanism has at least this many blocking pairs at some profile. Appendix~\ref{app:pairs} extends the lower bound to unequal sides and to the full preference domain.

\section{Proofs of the efficiency results}\label{app:efficient}

\begin{proof}[Proof of Proposition~\ref{prop:efficient}]
Fix $\pref\in\cPc$ and write $\mu=\phi^\star(\pref)$. Suppose a matching $\mu'$ weakly improves every worker. Proceed by induction over stages. If the workers from earlier stages keep their partners, each worker in the current stage must be matched under $\mu'$ to a firm still available at the start of that stage: remaining unmatched would be strictly worse. When the two workers have different favorites, both receive their favorite available partners under $\mu$, so both must keep them. When they have a common favorite, the worker preferred by that firm must keep their assignment. The other worker receives their favorite among the other available firms, and must keep that partner as well. If the stage consists of a single worker, that worker must keep their favorite remaining firm. This completes the induction, so each worker's assignment is unchanged and no worker is strictly better off. Every pair includes a worker, so fixing all workers' assignments fixes the entire matching. A joint Pareto improvement is therefore impossible. When $m=n$, the same argument with the roles of workers and firms interchanged shows that the firm-choosing counterpart is Pareto efficient for firms and jointly Pareto efficient.
\end{proof}

\begin{proof}[Proof of Corollary~\ref{cor:efficient}]
The lower bound in Theorem~\ref{thm:main} holds for all weakly group strategy-proof mechanisms on $\cPc$, so it also applies to any of the restricted classes. By Theorem~\ref{thm:main} and Proposition~\ref{prop:efficient}, Serial Pair Dictatorship satisfies both requirements and attains the lower bound.
\end{proof}

\section{Proofs for Sections~\ref{sec:results} and~\ref{sec:ext}}\label{app:ext}

Throughout this appendix there are $m$ workers and $n\ge m$ firms. Write $E$ for all worker--firm pairs and $M(\pref)$ for the pairs that are mutually acceptable at $\pref$.

\subsection{Preliminaries}

The upper sets and canonical selector from Appendix~\ref{sec:lower} apply on the full domain, including the outside option as a possible assignment. The equivalence in Lemma~\ref{lem:equiv} is used only to establish strong group strategy-proofness of an upper-bound construction. Each lower bound uses weak group strategy-proofness. Restricting a weakly (strongly) group strategy-proof mechanism from $\cP$ to $\cPc$ preserves weak (strong) group strategy-proofness, since every deviation within $\cPc$ is also a deviation within $\cP$; on $\cPc$ no agent blocks alone.

\subsection{Proof of Theorem~\ref{thm:main}}\label{app:pairs}

\begin{proof}
\emph{Upper bound.} Appendix~\ref{app:upper} proves that $\phi^\star$ is strongly group strategy-proof on $\cP$, hence on $\cPc$ by the preliminaries, and bounds its number of blocking pairs.

\emph{Lower bound.} Let $\phi$ be weakly group strategy-proof on $\cP$. Its restriction to $\cPc$ is weakly group strategy-proof on $\cPc$ by the preliminaries, and at each profile in $\cPc$ the original and restricted mechanisms have the same outcome and therefore the same blocking pairs. It therefore suffices to show that every weakly group strategy-proof mechanism on $\cPc$ has a profile in $\cPc$ with at least $\floor{(m-1)^2/2}$ blocking pairs. If $m=n$, this is the result of Appendix~\ref{sec:lower}. Let $m<n$, and let $\phi$ be weakly group strategy-proof on $\cPc$. Fix a set $Y$ of $m$ firms, a fixed order $\succ^\dagger$ over the other firms, and fixed reports of the other firms that rank every worker above the outside option. For a balanced profile $\pref$ over the workers and $Y$, extend it to the full market: a worker ranks the members of $Y$ as in $\pref$, followed by the other firms in the order $\succ^\dagger$ and then the outside option. A firm in $Y$ ranks the workers as in $\pref$ and puts the outside option last. Let $\psi(\pref)$ consist of the pairs of $\phi$ at the extended profile that lie within the workers and $Y$, so that a worker matched outside $Y$ is unmatched under $\psi$. A member of $Y$ has the same assignment under $\phi$ and $\psi$, and a worker prefers each member of $Y$ to every outcome under $\phi$ that is unmatched under $\psi$. Hence every strict gain at a projected true profile is strict at its extension. An all-strict improving deviation of projected agents would therefore violate weak group strategy-proofness of $\phi$. Thus $\psi$ is weakly group strategy-proof on the balanced complete-acceptance domain, and by Appendix~\ref{sec:lower} some balanced profile has at least $\floor{(m-1)^2/2}$ pairs that block $\psi$. Each such pair blocks $\phi$ at the extended profile: a worker who is unmatched under $\psi$ prefers every member of $Y$ to their outcome under $\phi$, and a member of $Y$ has the same outcome under both.
\end{proof}

\subsection{Stable matching on a fixed tree}\label{app:tree}

Let $T$ be a set of worker--firm pairs that forms a spanning tree on a set of agents, and for a profile $\pref$ let $T_{\pref}=T\cap M(\pref)$. Say that a matching $\mu$ with pairs in an edge set $E'$ is \emph{stable on $E'$} at $\pref$ if no pair of $E'$ blocks $\mu$.

\begin{lemma}\label{lem:treestable}
Let $E'$ be a forest of mutually acceptable pairs at $\pref$. Then there is exactly one matching that is stable on $E'$ at $\pref$. It is obtained by repeatedly matching two agents who rank each other first among their remaining neighbors in $E'$ and removing them.
\end{lemma}

\begin{proof}
If $E'$ has an edge, start at an endpoint and repeatedly move to the most preferred neighbor in $E'$ of the current agent. The first repetition closes a directed cycle of favorite-neighbor steps. Since the underlying graph is a forest, the cycle has length two: its endpoints $x$ and $y$ rank each other first among their neighbors in $E'$. Every matching that is stable on $E'$ contains $\{x,y\}$, because otherwise this pair blocks. Removing $x$, $y$, and their edges leaves a forest on which the rest of a stable matching must be stable, and conversely a stable matching on the remaining forest together with $\{x,y\}$ is stable on $E'$: an edge from $x$ or $y$ to a remaining agent does not block, because $x$ and $y$ are matched to their favorite neighbors. Induction on the number of edges completes the proof; with no edges, the empty matching is the only one.
\end{proof}

\begin{proof}[Proof of strong group strategy-proofness and the tree bound]
The tree mechanism $\phi^T$ returns the matching stable on $T_{\pref}$. It is individually rational. A pair of $T$ does not block $\phi^T(\pref)$: if both members prefer each other to their outcomes, which are acceptable partners or being unmatched, the pair is mutually acceptable and lies in $T_{\pref}$. If $T$ spans the market, at most $(m-1)(n-1)$ pairs can block: those outside the tree. This is the upper bound in Theorem~\ref{thm:ext}.

The tree mechanism is strongly group strategy-proof. Let a coalition $S$ report $\pref_S'$ at the true profile $\pref$, and let $\mu=\phi^T(\pref)$ and $\mu'=\phi^T(\pref_S',\pref_{-S})$, with $\mu'(v) \succeq_v \mu(v)$ for all $v\in S$. Every pair of $\mu'$ lies in $T_{\pref}$: it lies in $T$, its members outside $S$ report truthfully, and a member $v\in S$ satisfies $\mu'(v) \succeq_v \mu(v) \succeq_v v$. Let $e_1,e_2,\dots$ be the pairs of $\mu$ in the order in which the procedure of Lemma~\ref{lem:treestable} forms them at $\pref$, and suppose that $e_k=\{x,y\}$ is the first one not in $\mu'$. When $e_k$ is formed, $y$ is the favorite of $x$ among the neighbors of $x$ in $T_{\pref}$ that are not endpoints of any of $e_1,\dots,e_{k-1}$, and $\mu'$ matches $x$ to such a neighbor or leaves $x$ unmatched. Hence $x$ strictly prefers $y$ to $\mu'(x)$, and likewise $y$ strictly prefers $x$ to $\mu'(y)$. Neither $x$ nor $y$ is in $S$, so both report truthfully, $\{x,y\}$ lies in $T_{(\pref_S',\pref_{-S})}$, and the pair blocks $\mu'$ on that forest, a contradiction. So every pair of $\mu$ is a pair of $\mu'$. A pair of $\mu'$ that is not in $\mu$ lies in $T_{\pref}$ and joins two agents who are unmatched under $\mu$, so it would block $\mu$ on $T_{\pref}$. Hence $\mu'=\mu$, and no member of $S$ gains.
\end{proof}

\subsection{Proof of Theorem~\ref{thm:alone}}\label{app:alone}

\subsubsection{Upper bound}

\begin{proof}
\emph{Construction.} Use the worker order from Serial Pair Dictatorship. If $m=n$, reserve the last $\min\{m,2\}$ workers; if $m<n$ and $m$ is odd, reserve only the last worker; otherwise reserve none. Partition the unreserved workers (the \emph{prefix}) into successive pairs, followed by a singleton if their number is odd. In a two-worker stage, each worker chooses their favorite option: a remaining firm or staying unmatched. Unless both choose the same firm, each receives their choice. If both choose the same firm, it takes the worker it prefers, even if it finds that worker unacceptable. The other worker then chooses again with that firm no longer available. A worker alone in a stage receives their favorite among the remaining firms and their outside option. Firms assigned in the stage are removed.
If any worker is reserved, the \emph{residual market} consists of the reserved workers and the firms left after the prefix. In a balanced market, fix a spanning tree in advance for each possible residual market and run the tree mechanism on it. In an unbalanced market with a reserved worker, use the star joining that worker to all remaining firms. With no reserved worker, the mechanism ends after the prefix.

\emph{Strong group strategy-proofness.} We show that the mechanism is strategy-proof and nonbossy. A prefix worker $w$ in a stage with a second worker $w'$ faces a menu that does not depend on their report: all remaining firms and staying unmatched, minus the favorite option of $w'$ if this option is a firm who ranks $w'$ above $w$. The worker receives their favorite option from this menu. If the report of $w$ changes but their outcome does not, then $w'$ receives the same outcome, so the stage, the set of remaining agents, and all later stages are unchanged. A worker alone in a prefix stage chooses from a menu independent of their report, and keeping their outcome leaves the set of remaining agents unchanged. A firm's report is used in the prefix only in a stage in which both workers name this firm, and it then receives its preferred worker, whatever it reports. So a firm who is not contested cannot affect the prefix, and a contested firm cannot gain from a misreport; keeping its partner also leaves the entire stage unchanged. The reserved workers do not act in the prefix, and a firm remaining after the prefix cannot have been contested (a contested firm is assigned immediately). Thus a report change by one of these agents cannot change the prefix. The residual tree mechanism is strategy-proof and nonbossy on the residual market by Appendix~\ref{app:tree}. So the mechanism is strategy-proof and nonbossy, and therefore strongly group strategy-proof by Lemma~\ref{lem:equiv}.

\emph{Count.} A prefix worker never blocks alone, because they choose from a menu that includes staying unmatched, and the residual tree mechanism is individually rational. So only firms matched in the prefix can block alone; there are at most $\max\{m-2,0\}$ of them if $m=n$, $m-1$ if $m<n$ and $m$ is odd, and $m$ if $m<n$ and $m$ is even. Consider blocking pairs. A prefix worker $w$ prefers no firm that was available at the start of their stage to their eventual assignment, except possibly a firm they lost to the other worker. Such a firm ranks that other worker higher and does not block with $w$. Hence, for two workers in different stages, where the residual workers count as one stage, the only pair that can block is the later worker together with the partner of the earlier worker; workers in the same prefix stage contribute no blocking pair. If the earlier worker stays unmatched, there is no such pair, and a firm who is unmatched at the end was available to every prefix worker and blocks with none of them. The inter-stage count omits one pair of workers for each two-worker prefix stage and, when the residual market has two workers, one further pair. In the balanced case with $m\ge2$ this omits $\floor{(m-2)/2}+1=\floor{m/2}$ pairs. In the other cases there are $\floor{m/2}$ two-worker prefix stages. The inter-stage count is therefore at most $\binom m2-\floor{m/2}$. Only the balanced case can add blocking pairs within the residual market. A residual market with $r$ firms and two workers has $2r$ pairs, of which $r+1$ lie on the tree and cannot block, so at most $r-1$ residual pairs block. If $m=n=1$, the residual tree contains the only pair and $B=0$. If $m=n\ge2$ and $k$ firms are matched in the prefix, then $r=m-k$, and the total is at most
\[
\binom m2-\floor{\frac m2}+k+(m-k-1)=\floor{\frac{(m-1)^2}{2}}+m-1=\floor{\frac{m^2-1}{2}}.
\]
For $m=n=2$ the residual market is the whole market. If $m<n$, there is no residual stage when $m$ is even, and the residual star has no off-tree pairs when $m$ is odd. The total is at most $\floor{(m-1)^2/2}+m=m^2/2$ for even $m$ and $\floor{(m-1)^2/2}+m-1=(m^2-1)/2$ for odd $m$.
\end{proof}

\subsubsection{Lower bound}

We reduce to a balanced market or a market with one surplus firm, construct a profile using a forest of comparisons, and count blocking pairs and agents who block alone component by component.

\begin{lemma}[Reduction to one surplus firm]\label{lem:alone-reduction}
Let $n>m$. For every weakly group strategy-proof mechanism on the full domain with $m$ workers and $n$ firms, there is a weakly group strategy-proof mechanism on the full domain with $m$ workers and $m+1$ firms whose worst-case value of $B$ is no larger.
\end{lemma}

\begin{proof}
Fix $m+1$ firms and the reports of the others. Extend each worker's report over these $m+1$ firms and the outside option by replacing the outside option with a block that consists of the outside option followed by the other firms in a fixed order. Restrict the outcome to the retained firms and the workers. For a worker, an option ranked above the outside option in the reduced market is ranked above every outcome of the block in the full market, and an option ranked below it is ranked below the entire block. Retained firms have the same assignments in both markets. Every strict gain under the projection is therefore strict at the full true profile, so an all-strict improving projected coalition would contradict weak group strategy-proofness of the original mechanism. An agent who blocks alone in the projection is matched there and has the same assignment in the full market. A projected blocking pair also blocks in the full market: the firm has the same assignment, and the worker either has the same assignment or prefers the firm to every outcome in the block. The projected mechanism therefore has a worst-case count no larger than that of the original mechanism.
\end{proof}

It suffices to take $n=m$ or $n=m+1$. Fix a weakly group strategy-proof mechanism $\phi$ on $\cP$ and let $h$ be its selector from Lemma~\ref{lem:weak-canonical}. We use the contour at a named matching as in Appendix~\ref{sec:lower}: agent $v$ \emph{desires} $x$ if $x$ is in its upper set there. A pair blocks if each member desires the other, and an agent blocks alone if it desires its outside option. Both types of blocker for $h$ are realized for $\phi$ by property (a) of that lemma. We do not complete the matching, since doing so could change which agents block alone.

The \emph{canonical order} of agent $v$ lists $O(v)$ from earliest to latest, followed by $v$ itself. A flag profile $\theta$ assigns $\theta_v(x)\in\{0,1\}$ to every agent $v$ and every $x\in O(v)$, and we set $\theta_v(v)=1$. Agent $v$ submits the order $\pref_v^\theta$ over $O(v)\cup\{v\}$ that lists the members with flag $1$ in canonical order, followed by the members with flag $0$ in reverse canonical order. Lemma~\ref{lem:flags} holds for $x,y\in O(v)\cup\{v\}$ with the same proof. In particular, $v$ ranks the outside option above a partner $x$ if and only if $\theta_v(x)=0$.

Fix a matching $q$ with $k$ pairs. We write its pairs as matched pairs $\{w_i,\hf_i\}$ with $i\in K_q$, where $K_q\subseteq\{1,\dots,m\}$ has $k$ elements and $\hf_i=f_{p_i}$. We call an agent unmatched under the fixed comparison matching $q$ a \emph{blank}. This refers to $q$, not to whether that agent is matched under an alternative outcome. There are $u=m-k$ blank workers and $n-k$ blank firms. For $x\in O(v)$, we say that $x$ \emph{precedes the outcome of} $v$ if $v$ is a blank or $x$ is earlier than $q(v)$, and we call the flag $\theta_v(x)$ \emph{visible} in this case. A worker and a firm who are not matched to each other under $q$ form a \emph{doubly visible} pair if both of their flags are visible. Let $V_q$ be the set of doubly visible pairs. It consists of the pairs $(w_i,\hf_j)$ with $i<j$ and $p_i>p_j$, the pairs $(w_i,y)$ with $y$ a blank firm earlier than $\hf_i$, the pairs $(x,\hf_j)$ with $x$ a blank worker earlier than $w_j$, and all pairs of a blank worker and a blank firm.

Matched-pair flag vectors $(\xi,\eta)\in\{0,1\}^{K_q}\times\{0,1\}^{K_q}$ satisfy $(\xi_i,\eta_i)\ne(1,1)$, as in Appendix~\ref{sec:lower}. Only agents matched under $q$ can be low: $w_i$ is low if $\xi_i=0$, and $\hf_i$ is low if $\eta_i=0$. For $G\subseteq V_q$, write $b=(b^{\mathrm W}_{wf},b^{\mathrm F}_{wf})_{(w,f)\in G}\in\{0,1\}^{2|G|}$ and define the contour $U_G(b)$ at $q$ as follows.
\begin{enumerate}[label=(\roman*),nosep]
\item If $(w,f)\in G$, then $w$ desires $f$ if and only if $b^{\mathrm{W}}_{wf}=1$, and $f$ desires $w$ if and only if $b^{\mathrm{F}}_{wf}=1$.
\item If $(w,f)\notin G$ and $w$ and $f$ are not matched to each other, then $w$ desires $f$ if and only if $f$ precedes the outcome of $w$ or $w$ is low, and $f$ desires $w$ if and only if $w$ precedes the outcome of $f$ or $f$ is low.
\item A matched agent desires the outside option if and only if it is low.
\end{enumerate}
\begin{lemma}[Comparisons at the named matching]\label{lem:alone-decomp}
For any matching $q$, supported matched flags, and $G\subseteq V_q$, every contour $U_G(b)$ and every enlargement of its upper sets at $q$ have the following properties.
\begin{enumerate}[label=(C\arabic*),nosep]
\item\label{C1} Every low matched agent blocks alone.
\item\label{C2} Every pair in $V_q\setminus G$ blocks.
\item\label{C3} If $i<j$ and matched pairs $i$ and $j$ are aligned, then $(w_i,\hf_j)$ blocks if $w_i$ is low, and $(w_j,\hf_i)$ blocks if $\hf_i$ is low.
\item\label{C4} If $x\in O(v)$ and $v$ and $x$ are not joined by a pair of $G$, then $v$ desires $x$ whenever $v$ is blank or whenever $v$ is low and $x\ne q(v)$.
\end{enumerate}
\end{lemma}

\begin{proof}
At a matched agent, an earlier name is preferred exactly when it has flag $1$, while a later name is preferred exactly when the agent is low. At a blank the assigned name is the permanently flagged outside option, so a partner is preferred exactly when it has flag $1$. These comparisons give (i)--(iii) above. They imply \ref{C1}--\ref{C4}; in the aligned case, the earlier pair's low member desires the other pair's opposite-side member, who in turn desires that earlier name. Enlarging the upper sets preserves each of these conclusions.
\end{proof}

For each $G$, let $\Gamma(G)$ be the physical graph on $N$ with edge set $q\cup G$, and call an agent active if incident to $G$. Contract each matching edge of $\Gamma(G)$ to a vertex and orient each remaining edge from the vertex of its worker to the vertex of its firm. Call the resulting directed graph $\mathcal D$ and its vertices \emph{labels}. Each label represents either a matched pair or a blank. For a label $a$, let $w(a)$ be its worker and $f(a)$ its firm, when they exist. A source is a label with no incoming arc; a sink has no outgoing arc. A component of $\mathcal D$ means a connected component after ignoring directions. A component $T$ is \emph{nontrivial} if it has at least two labels, and $N_T$ is the set of agents represented by the labels of $T$.

\begin{lemma}[Forest structure and directed paths]\label{lem:alone-forest}
Suppose $G\subseteq V_q$ and the undirected contraction is a forest. Then $\Gamma(G)$ is a forest. If $\mathcal D$ has $c$ components, including isolated labels, then $k+|G|=m+n-c$. In nontrivial components, blank workers are sources and blank firms are sinks; every blank is active, the firm of a matched source and the worker of a matched sink are inactive, and both members of every other matched pair are active.
\begin{enumerate}[label=(D),nosep]
\item\label{Dpath} If $\mathcal D$ has a directed path from $a$ to $a'\ne a$, then $(w(a),f(a'))\in V_q$. If the path has at least two arcs, this pair is not in $G$, because $\mathcal D$ is a forest, so it blocks by~\ref{C2}.
\end{enumerate}
\end{lemma}

\begin{proof}
Contracting the $k$ matching edges in $\Gamma(G)$ preserves the $c$ components and leaves a forest on $m+n-k$ labels. Thus $|G|=m+n-k-c$. The physical graph has $m+n$ vertices, $k+|G|=m+n-c$ edges, and $c$ components, so it too is a forest. Only outgoing arcs are possible at a blank worker, and only incoming arcs at a blank firm. At a matched label, the worker is active exactly when there is an outgoing arc, and the firm is active exactly when there is an incoming arc. This gives the activity claims and shows that blanks appear on directed paths only as endpoints.

An arc from $a$ to $a'$ comes from a pair of $V_q$, so $w(a)$ is earlier than $w(a')$ if $a'$ is a matched pair, and $f(a')$ is earlier than $f(a)$ if $a$ is a matched pair. Along a directed path, the intermediate labels are matched pairs, and the indices of their workers increase while those of their firms decrease. This proves \ref{Dpath}.
\end{proof}

\begin{lemma}[A selected forest on the full domain]\label{lem:alone-promotion}
There exist a profile $\pref^*$ with a matching $q$ satisfying $h(\pref^*)=q$, supported matched flags, and $G\subseteq V_q$ with forest contraction such that the contour at $q$ contains $U_G(b)$ for some $b$. In every nontrivial component $T$, for each directed path from a source $r$ to a sink $t$:
\begin{enumerate}[label=(\alph*),nosep]
\item If $r$ is matched, its inactive firm desires every worker of $T$ other than $w(r)$ and $w(t)$ (if $t$ has a worker).
\item If $t$ is matched, its inactive worker desires every firm of $T$ other than $f(t)$ and $f(r)$ (if $r$ has a firm).
\end{enumerate}
\end{lemma}

\begin{proof}
\emph{Signed expansion.} Give the endpoint flags of an edge the signed weight $\Dz$ with values $(-1,1,1,0)$ on $(00,01,10,11)$, and put
\[
  \omega(\theta)=\prod_{(w,f)\in E}\Dz\bigl(\theta_w(f),\theta_f(w)\bigr).
\]
The weights $\omega$ sum to one. Let $D_1(a,b)=(-1)^{a+b}$, so $\Dz=\delta_{11}-D_1$ where $\delta_{11}$ is unit mass at $11$. Integrate $\sum_q I_q(\pref^\theta)=1$ against $\omega$. In the contribution of each named $q$, expand this identity for $\Dz$ on every edge outside $q$. A term is now indexed by $q$ and any subset $G\subseteq E\setminus q$: use $-D_1$ on $G$, $\delta_{11}$ on the other off-matching edges, and $\Dz$ on $q$. In particular no visibility or acyclicity condition has yet been imposed.

A component $T$ of $q\cup G$ specifies its own matching edges and $G$ edges. The signed weight and report map in the term factor across these components: within $T$ assign the indicated signed weights to the flags on its matching and $G$ edges, and set all its other endpoint flags, including flags of partners outside the component, to $1$. Denote this signed local report measure by $L_T$. Its definition depends only on the named component and the fixed label orders. Thus the expansion so far is
\[
\sum_{q,G}\Bigl(\bigotimes_{T\text{ of }q\cup G}L_T\Bigr)[I_q]=1,
\]
where brackets denote evaluation by a signed measure.

\emph{Local replacements.} For each component choose a new measure $L_T'$ as follows. Use zero if it contains an edge of $G$ not doubly visible, or if its undirected contraction is cyclic. Otherwise keep the same signed flag weights. Starting from the raw upper sets at its matching assignments, make each addition specified in (a) and (b), whenever the promoting reporter and the target name exist. Take the additions in a fixed order, skipping a membership already present, and realize the resulting upper sets by strict reports. A singleton component needs no change. These choices are local to the component. We show that replacing $\prod_T L_T$ by $\prod_T L_T'$ throughout the signed expansion leaves the sum equal to one.

\emph{Resumming the exterior.} Expand the product using $L_T'=L_T+(L_T'-L_T)$. The term with no differences is the original sum. In any other term, fix the collection of components whose difference is used, including their physical agents, their assignments under $q$ (also fixing blanks), and $G$ edges. Such marked components have disjoint agents. Every partial matching of the remaining agents and every subset of its off-matching edges gives a legitimate extension of these fixed components, with all boundary flags $11$. The unmarked factors are the original measures, with no restrictions on their components. For each exterior matching, summing over its off-matching subsets restores $\delta_{11}-D_1=\Dz$ on all exterior edges; the exterior matching edges already have weight $\Dz$. The exterior report measure after this sum therefore does not depend on the exterior matching. The marked factors also do not depend on that matching. Summing $I_q$ over these completions now gives the cylinder $J$ specifying all marked assignments, including the status of unmatched agents. It remains to show that for each fixed exterior report profile and nonempty collection $\mathcal T$ of marked components,
\[
\Bigl(\bigotimes_{T\in\mathcal T}(L_T'-L_T)\Bigr)[J]=0.
\]

\emph{Cancelling the marked differences.} If a marked component has a $G$ half-edge invisible at its endpoint, its difference is $-L_T$. Toggling that endpoint's flag preserves its upper set at its prescribed assignment by Lemma~\ref{lem:flags}. Thus it preserves $J$ and reverses the sign, cancelling the term.

In all other marked components every edge of $G$ is doubly visible. Their directed contractions are acyclic: blank workers are pure sources, blank firms pure sinks, and arcs between matched labels point from smaller to larger worker indices. In a cyclic component the measure difference is again $-L_T$; choose the designations of Lemma~\ref{lem:cyclic-compatibility}. In a tree component telescope its measure difference into one addition at a time. The promoting agent is inactive, so whether an addition is needed is independent of all $G$ flags after the matching flags are fixed. Changes of representative that leave the upper sets at the prescribed matching unchanged have no effect on $J$. For an individual addition, take the designations of Lemma~\ref{lem:promotion-compatibility}.

Fix the matching flags and all undesignated flags in each marked component, and take one term in each tree telescope. At an active agent the designated flag controls just the membership of the designated neighbor in the upper set at the prescribed assignment. Realize its two reports by swapping that neighbor and the prescribed assignment in adjacent positions, leaving all other upper comparisons unchanged. The addition at a promoting agent is realized by the analogous adjacent swap. The same swap is valid when the prescribed assignment is the outside option. These representatives can be used simultaneously: the marked agents are distinct and $J$ depends on their reports only through the upper sets at the prescribed assignments. With the fixed weights removed the resulting sum is the alternating difference on this cube. A feasible matching giving every reporter one of their two swapped assignments must retain every marked component by the corresponding compatibility lemma. Lemma~\ref{lem:cylinder-cancel} makes the difference zero. Restoring the fixed coordinates and signs proves that every group with a marked factor vanishes.

The replaced sum is therefore one. Some remaining term and some flag realization contribute nonzero weight at a selected matching $q$. On its matching edges $\Dz(1,1)=0$; its off-matching edges outside $G$ are fixed at $11$. The surviving components are forests. Their additions give (a) and (b), and all other comparisons from $U_G(b)$ are retained.
\end{proof}

Fix a profile $\pref^*$ given by Lemma~\ref{lem:alone-promotion}; properties \ref{C1}--\ref{C4} apply to its contour.

In each matched pair choose a low member as its \emph{primary} member. If the pair is a source or a sink of a nontrivial component and its inactive member is low, choose that member. The \emph{baseline} $\mathfrak B$ consists of the following agents and pairs. Some of its pairs lie in $G$ and are not guaranteed to block:
\begin{itemize}[nosep]
\item the $k$ primary members, each of which blocks alone by~\ref{C1};
\item for every two matched pairs, reserve one worker--firm pair: take the worker of the earlier matched pair and the firm of the later matched pair if the two matched pairs are inverted (whether or not this worker--firm pair lies in $G$); if they are aligned, choose one of the pairs that blocks by~\ref{C3}. This gives $\binom k2$ pairs;
\item the pairs of a primary member with a blank on the other side;
\item the $u(n-k)$ pairs of a blank worker and a blank firm.
\end{itemize}
A \emph{credit} for $T$ is a worker--firm pair outside the baseline $\mathfrak B$, with both endpoints in $N_T$. It must either belong to $G$ or block $q$ at $\pref^*$. An edge of $G$ outside $\mathfrak B$ need not block: it gives back one unit because we subtract all of $G$ from the baseline count, not just the edges in $\mathfrak B$.

\begin{lemma}[Credits within a component]\label{lem:alone-credits}
Let $T$ be a component of $\mathcal D$ with $k_T$ matched pairs. If $T$ contains blanks on $e_T$ sides of the market, then at least $k_T/2+e_T/2-1$ credits come from $T$.
\end{lemma}

\begin{proof}
If $T$ is trivial, then $k_T+e_T=1$ and there is nothing to show. If $T$ is nontrivial and has no agent unmatched under $q$, restrict $q$ to $N_T$, keeping the order on each side. Every matching edge has a low endpoint, property~\ref{C4} supplies the low agents' preferences outside $G$, and Lemma~\ref{lem:alone-promotion} gives the required promotions. Lemma~\ref{lem:balanced-component} gives at least $\ceil{k_T/2}-1$ blocking pairs between matched agents of $T$ that are neither reserved nor in $G$; these are credits.

Let $T$ be nontrivial and contain a blank. Its sources are its blank workers and its matched pairs without incoming arcs, and its sinks are its blank firms and its matched pairs without outgoing arcs. Let $J$ be the set of its other matched pairs, which we call internal, and let $\mathcal S$ be the bipartite graph on the sources and sinks of $T$ in which a source and a sink are adjacent if $\mathcal D$ has a directed path from the source to the sink. The graph $\mathcal S$ is connected: every directed edge lies on a source--sink path; paths that meet link their endpoints in $\mathcal S$ by concatenating prefixes and suffixes at a common label. Paths covering adjacent edges of the tree therefore link all sources and sinks. Call a matched source or sink a \emph{low endpoint} if its inactive member is low, so that this member is primary, and a \emph{high endpoint} otherwise, so that its active member is low and primary. Let $g$ be the number of low endpoints, and let $h_{\mathrm{src}}$ and $h_{\mathrm{snk}}$ be the numbers of high sources and high sinks. Then $k_T=|J|+g+h_{\mathrm{src}}+h_{\mathrm{snk}}$. Pairs in $\mathfrak B$ that join a matched agent and a blank always contain a primary member, which we use repeatedly.

\emph{Internal matched pairs.} Let $i\in J$, and take a source $r$ and a sink $t$ with a directed path from $r$ to $t$ through $i$. Suppose first that $w_i$ is primary. If $r$ is a matched pair, Lemma~\ref{lem:alone-promotion}(a) makes $f(r)$ desire $w_i$, and $w_i$ desires $f(r)$ by \ref{C4}. The pair $(w_i,f(r))$ blocks. It is not in $G$, because $f(r)$ is inactive, and it is not in $\mathfrak B$, because the reserved pair for $r$ and $i$ is $(w(r),\hf_i)$. If $r$ is a blank worker, consider the pair $(w(r),\hf_i)$. If $r\to i$ is an arc, the pair is in $G$; otherwise it blocks by~\ref{Dpath}. In both cases it is not in $\mathfrak B$, because $\hf_i$ is not primary. If $\hf_i$ is primary, the symmetric argument with $t$ gives the pair $(w(t),\hf_i)$ or $(w_i,f(t))$. Each internal matched pair gives one credit. The credited pair joins the internal matched pair to a source or a sink, so distinct internal matched pairs give distinct credits.

\emph{Low endpoints.} Call an edge of $\mathcal S$ between a source $s$ and a sink $t$ \emph{rewarding} if one endpoint is a low endpoint and the other is a low endpoint, a blank, or a high endpoint with at least two neighbors in $\mathcal S$. A rewarding edge gives a credit. If $s$ and $t$ are matched pairs, consider the pair $(w(t),f(s))$. Both members are inactive, so the pair is not in $G$, and it is not reserved, because the reserved pair is $(w(s),f(t))$. The firm $f(s)$ desires $w(t)$: by \ref{C4} if $s$ is a low endpoint, and otherwise by Lemma~\ref{lem:alone-promotion}(a) along a path from $s$ to another neighbor of $s$ in $\mathcal S$. Similarly, $w(t)$ desires $f(s)$. So the pair blocks. If $t$ is a blank and $s$ is a low endpoint, consider the pair $(w(s),f(t))$. It is in $G$ if $s\to t$ is an arc and blocks by~\ref{Dpath} otherwise, and it is not in $\mathfrak B$, because $w(s)$ is not primary. The case of a blank source and a low-endpoint sink is symmetric. Every low endpoint lies on a rewarding edge. Otherwise all neighbors of a low endpoint in $\mathcal S$ are high endpoints with only this neighbor. Since $\mathcal S$ is connected, it would then consist of this endpoint and its neighbors, and $T$ would have no blank. A rewarding edge has at most two low endpoints, so this step gives at least $g/2$ credits.

\emph{High endpoints.} Let $s$ be a high source. If $T$ contains a blank worker $x$, Lemma~\ref{lem:alone-promotion}(a) makes $f(s)$ desire $x$, and $x$ desires $f(s)$ by \ref{C4}. The pair $(x,f(s))$ blocks, it is not in $G$, and it is not in $\mathfrak B$, because $f(s)$ is not primary. This gives $h_{\mathrm{src}}$ credits. If $T$ contains no blank worker, let $s$ and $s'$ be two high sources. Their workers are low, so $w(s)$ desires $f(s')$ and $w(s')$ desires $f(s)$ by~\ref{C4}. By Lemma~\ref{lem:alone-promotion}(a), $f(s')$ desires $w(s)$ and $f(s)$ desires $w(s')$. Both pairs block, neither is in $G$, and at most one is reserved. This gives $\binom{h_{\mathrm{src}}}2$ credits. The same argument applies to high sinks.

The credits of the three kinds are distinct. Those of the first kind contain an agent of an internal matched pair. Those of the second kind join an agent of a source label to an agent of a sink label, and different rewarding edges give different pairs. Those of the third kind join agents of two source labels or of two sink labels. For high sources, the contribution is at least $h_{\mathrm{src}}/2$ if $T$ contains a blank worker and at least $(h_{\mathrm{src}}-1)/2$ otherwise, since $\binom{h_{\mathrm{src}}}{2}\ge(h_{\mathrm{src}}-1)/2$. The same holds for high sinks and blank firms. The loss of $1/2$ is needed on at most $2-e_T$ sides, so the number of credits of $T$ is at least
\[
|J|+\frac g2+\frac{h_{\mathrm{src}}+h_{\mathrm{snk}}}{2}-\frac{2-e_T}{2}
\ \ge\ \frac{k_T}{2}+\frac{e_T}{2}-1 .
\]
\end{proof}

\begin{proof}[Proof of the lower bound from the component counts]
Every primary member blocks alone, and every pair in $\mathfrak B\setminus G$ blocks, by \ref{C1}--\ref{C4}. Each primary member is on the other side from at least $u$ blanks, so $|\mathfrak B|\ge k+\binom k2+ku+u(n-k)$. Credits lie outside $\mathfrak B$, and every edge of $G$ outside $\mathfrak B$ is a credit in its own component. Credits outside $G$ are actual blockers. Thus the number of agents and pairs that block $q$ at $\pref^*$ is at least
\begin{equation}\label{eq:creditcount}
|\mathfrak B\setminus G|+\#\{\text{credits outside }G\}=|\mathfrak B|-|G|+\sum_T(\text{credits of }T).
\end{equation}

Credits of different components are distinct. Let $e$ be the sum of the numbers $e_T$ over all components. By Lemma~\ref{lem:alone-credits}, the sum in~\eqref{eq:creditcount} is at least $k/2+e/2-c$. By Lemma~\ref{lem:alone-forest}, $k+|G|=m+n-c$.

Let $n=m$, so that there are $u$ blanks on each side. Then~\eqref{eq:creditcount} is at least
\[
k+\binom k2+ku+u^2-(2m-k-c)+\frac k2+\frac e2-c=\binom m2+\frac{u(u-3)}2+\frac{m-u}2+\frac e2 .
\]
If $u=0$, this equals $\binom m2+m/2$. If $u\ge1$, there are blanks on both sides, so $e\ge2$, and the expression is at least $\binom m2+m/2-1+(u-2)^2/2\ge\binom m2+m/2-1$. Since the number of blocking agents and pairs is an integer, it is at least $\binom m2+\ceil{m/2}-1=\floor{(m^2-1)/2}$.

Let $n=m+1$, so that there are $u$ blank workers and $u+1$ blank firms. Then~\eqref{eq:creditcount} is at least
\[
k+\binom k2+ku+u(u+1)-(2m+1-k-c)+\frac k2+\frac e2-c=\binom m2+\frac{u(u-1)}2-1+\frac{m-u}2+\frac e2 .
\]
There is a blank firm, so $e\ge1$, and $e\ge2$ if $u\ge1$. If $u=0$, the expression is at least $\binom m2+(m-1)/2$. If $u\ge1$, it is at least $\binom m2+(m-1)/2+(u-1)^2/2$. In both cases the number of blocking agents and pairs is at least $\binom m2+\ceil{(m-1)/2}=\binom m2+\floor{m/2}=\floor{m^2/2}$.

By Lemma~\ref{lem:weak-canonical}(a), the same comparisons and blockers occur at a profile of the original mechanism. Lemma~\ref{lem:alone-reduction} extends the unbalanced lower bound to all $n>m$. This completes the proof of Theorem~\ref{thm:alone}.
\end{proof}

\subsection{Proof of Theorem~\ref{thm:ext}}\label{app:ir}

The upper bound is proved in Appendix~\ref{app:tree}. For the lower bound, let $h$ be the canonical selector of Lemma~\ref{lem:weak-canonical} for a weakly group strategy-proof, individually rational mechanism. It remains individually rational because the comparison of each assignment with the outside option is preserved. Use the full-domain flag ballots above and write $I_\varnothing$ for the indicator that $h$ chooses the empty matching. On the support of $\Dz$ on every pair, no pair has flags $11$, so no pair is mutually acceptable. Individual rationality therefore forces the empty matching. The signed sum of $I_\varnothing$ against the product of $\Dz$ is one.

Expand $\Dz=\delta_{11}-D_1$ on every edge, as in the proof of Lemma~\ref{lem:alone-promotion}, where $D_1(a,b)=(-1)^{a+b}$. A term indexed by $G\subseteq E$ uses $-D_1$ on $G$ and flags $11$ elsewhere. Its measure factors over the physical connected components of $G$. We show that discarding every term with a cyclic component leaves the signed sum equal to one.

Replace a cyclic component's local measure with zero and expand the product of replacements into raw and difference factors. Fix a nonempty collection of marked cyclic components, prescribing their vertices and edges. They have disjoint vertices. Summing over exterior edge subsets restores $\Dz$ on exterior--exterior pairs; all boundary flags are $11$. For every fixed exterior flag profile of nonzero weight, no pair of exterior agents is mutually acceptable. Thus, by individual rationality,
\[
I_\varnothing = J,
\]
where $J$ is the cylinder indicator that every marked agent remains unmatched. Indeed, if all marked agents are unmatched, any remaining match would have to join two exterior agents, which is impossible. This equality holds for all choices of the marked reports with the exterior reports fixed.

In each marked component designate neighbors by directing one simple cycle cyclically and pointing off-cycle vertices toward that cycle along shortest paths. No two agents reciprocate their designation. Freeze all bits except the designated one at each marked agent. For each such agent the designated bit determines whether the named neighbor is above the outside option. Use adjacent-swap representatives for these two names, preserving the contour at the outside option at each corner, and hence preserving $J$. If every designated agent receives one of their two swapped assignments, any marked agent who is matched must be in a reciprocal designation edge inside their component. This is impossible, so all marked agents must be unmatched. By Lemma~\ref{lem:cylinder-cancel}, $J$ has zero joint alternating difference. Unfreezing bits and summing proves that every marked term vanishes.

The remaining signed sum is nonzero. Hence there is a forest $G$ and a flag profile at which $h$ chooses the empty matching and all pairs outside $G$ are mutually acceptable. All these pairs block, and a forest on $m+n$ vertices has at most $m+n-1$ edges. Thus at least $mn-(m+n-1)=(m-1)(n-1)$ pairs block. Lemma~\ref{lem:weak-canonical}(a) realizes these same blockers at an empty outcome of the original mechanism, proving the lower bound.

\clearpage
\bibliographystyle{plainnat}
\bibliography{references}

\end{document}